\documentclass[preprint,11pt,a4paper]{elsarticle}

\usepackage[T1]{fontenc}
\usepackage{lmodern}
\usepackage{amsmath,amssymb,amsthm}
\usepackage[hidelinks]{hyperref}
\hypersetup{pdfauthor={Tianhang Lu, Runtian Ren, Shengcai Liu}, pdftitle={An Optimal Algorithm for Online Line Aggregation with Delays}}

\journal{Theoretical Computer Science}
\newtheorem{theorem}{Theorem}
\newtheorem{lemma}[theorem]{Lemma}
\newcommand{\ALG}{\mathrm{ALG}}
\newcommand{\OPT}{\mathrm{OPT}}
\newcommand{\cost}{\operatorname{cost}}

\begin{document}
\begin{frontmatter}

\title{An Optimal Algorithm for\\Online Line Aggregation with Delays}

\author[sustech]{Tianhang Lu}
\ead{lutianhang@stu.ouc.edu.cn}
\author[sustech]{Runtian Ren}
\ead{renrt@sustech.edu.cn}
\author[sustech]{Shengcai Liu\corref{corresponding}}
\ead{liusc3@sustech.edu.cn}
\cortext[corresponding]{Corresponding author.}
\affiliation[sustech]{organization={Guangdong Provincial Key Laboratory of Brain-Inspired Intelligent Computation, Department of Computer Science and Engineering, Southern University of Science and Technology}, city={Shenzhen}, postcode={518055}, country={China}}

\begin{abstract}
In online line aggregation with delays, requests arrive over time on a half-line rooted at the origin.
A service of length $L$ serves all pending requests within distance $L$ of the origin and costs $L$.
Each request also incurs a linear waiting cost, and the objective is to minimize the sum of service and waiting costs.
The best previously known deterministic competitive ratio was $5$, and a lower bound of $4$ was known even for unit waiting rates.
We give a deterministic $4$-competitive algorithm for arbitrary positive waiting rates.
At each event, the algorithm chooses a service length and, when some requests remain, schedules a future event for those requests.
The choice bounds the cost of the current service and the waiting until the scheduled event.
The analysis charges each event to disjoint portions of the offline service and waiting costs.
\end{abstract}

\begin{keyword}
Online algorithms \sep Competitive analysis \sep Line aggregation \sep Linear waiting costs
\end{keyword}

\end{frontmatter}

\section{Introduction}

In aggregation problems, several requests can share a service, but holding requests for a common service incurs waiting costs.
An online algorithm must decide when to serve the requests it has seen and which of them to include, without knowing future arrivals.
We study this problem on an edge-weighted path rooted at an endpoint, or equivalently on the nonnegative half-line with the root at $0$.
Each service covers a prefix of the half-line, and the cost of the service is the length of that prefix.
The cost of waiting increases linearly for each request.

Khanna, Naor, and Raz~\citep{khanna2002control} introduced control message aggregation in the context of multicast communication.
For the path case, Brito, Koutsoupias, and Vaya~\citep{brito2004competitive} gave an $8$-competitive online algorithm.
Bienkowski et al.~\citep{bienkowski2013chain} improved the upper bound to $5$ with the deterministic algorithm \textsc{Balance} and proved a lower bound of $2+\varphi$, where $\varphi=(1+\sqrt{5})/2$.
The subsequent work of Bienkowski et al.~\citep{bienkowski2016mlap,bienkowski2021new} raised the lower bound to $4$ for linear waiting costs and established a tight bound of $4$ for the hard-deadline variant on paths.
For linear waiting costs, Lu et al.~\citep{lu2026line} recently gave an $(e+1)$-competitive randomized algorithm against an oblivious adversary.

\subsection{Our contribution}

We close the gap between the deterministic lower bound of $4$ and the upper bound of $5$ for linear waiting costs on a line.

\begin{theorem}\label{thm:main}
There is a deterministic online algorithm that serves every request on every finite input with positive waiting rates and has total cost at most $4\OPT$.
\end{theorem}

Together with the lower bound of Bienkowski et al.~\citep{bienkowski2016mlap,bienkowski2021new}, Theorem~\ref{thm:main} establishes $4$ as the optimal deterministic competitive ratio, even for unit waiting rates.

\textsc{Balance} serves prefixes at lengths that are powers of two.
Our algorithm chooses its service length from the current requests and uses their waiting rates to determine when to reconsider requests left after the service.
Specifically, it assigns these requests a scale and a scheduled time, which we call an appointment.
The service length and the appointment are chosen together so that the cost of the service plus the waiting up to the appointment is bounded by twice the scale.
When the algorithm selects a due appointment, the same choice yields a lower bound on the offline cost associated with its requests.
The proof uses the monotonicity of the scales assigned to a pending request to ensure that different events use disjoint portions of the offline cost.

Section~\ref{sec:model} defines the model.
Sections~\ref{sec:algorithm} and~\ref{sec:analysis} give the algorithm and its analysis.
\ref{app:zero} treats zero waiting rates.

\section{Preliminaries}\label{sec:model}

An instance $I$ is a finite collection of requests on $[0,\infty)$.
Each request $p$ has real parameters $(s_p,x_p,w_p)$, where $s_p\geq 0$ is its arrival time, $x_p>0$ is its position, and $w_p>0$ is its waiting rate.
At time $t$, the online algorithm has access to the clock and the triples of all requests with $s_p\le t$.

An instantaneous service of length $L$ at time $t$ costs $L$ and serves every pending request in $(0,L]$.
A schedule is a finite chronological sequence of services and is feasible if it serves all requests.
Let $t_p$ be the first time at which a service covers $p$ at or after $s_p$.
The waiting cost of $p$ is $w_p(t_p-s_p)$.
The total cost of a feasible schedule $O$ is
$$\cost(O)=\sum_{\text{services }(t,L)\text{ in }O}L+\sum_{p\in I}w_p(t_p-s_p).$$
We write $\OPT(I)$ for the infimum of feasible offline schedule costs and $\ALG(I)$ for the cost of the algorithm under consideration.
We say that an algorithm is $R$-competitive if $\ALG(I)\le R\OPT(I)$ for every $I$.

\section{The online algorithm}\label{sec:algorithm}

The algorithm maintains a set $F$ of fresh requests, which consists of the requests that have arrived since the preceding event.
The other pending requests are partitioned into groups.
Each group has an appointment $(r,d)$, where $r>0$ is its scale and $d$ is its scheduled time.
Initially $F$ and the collection of groups are empty.

\paragraph{Triggering an event}
At time $t$, let $W_t(y)=\sum_{p\in F,\,x_p\le y}w_p(t-s_p)$ be the waiting cost of fresh requests in $(0,y]$.
The next event occurs at the first time when an appointment is due or $W_t(y)=y$ for some $y>0$.
Between arrivals, each fresh prefix has an affine waiting cost, so the algorithm can schedule its earliest threshold crossing and update the schedule when a request arrives.
If several appointments are due, select one with the largest scale, breaking ties by creation order, and denote its scale by $r$.
Set $r=0$ if no appointment is due.
Let $N=\sum_{p\in F} w_p(t-s_p)$ and set
$$a=\max\{2r,N/2\}.$$
The active set $A$ consists of $F$ and all pending requests in groups of scale at most $a$.
Cancel the appointments of these groups.

\paragraph{Serving the active set}
Let $M=\max_{p\in A}x_p$.
If $M\le 2a$, serve the prefix $(0,M]$ and create no appointment.
If $M>2a$, let $V(z)=\sum_{p\in A,\,x_p>z}w_p$ and set
$$\tau=\max_{a\le z<2a}\frac{2a-z}{V(z)}.$$
Choose the largest maximizer $L$.
Serve the prefix $(0,L]$ and place the remaining requests of $A$ in a new group with appointment $(a,t+\tau)$.
If there is no pending request in $(0,L]$, omit the service and create the appointment as above.
After either case, clear $F$ and remove any served requests from the groups whose appointments were retained.

\paragraph{Example}
Suppose an event has scale $a=6$ and the positions and rates in $A$ are $(7,5)$, $(11,1)$, and $(20,1)$.
The quotients at $z=6,7,11$ are $6/7$, $5/2$, and $1$, respectively.
The algorithm serves to $7$ and schedules the two remaining requests at scale $6$ after $5/2$ units of time.
The service of length $7$ and the waiting of the two remaining requests up to that time sum to $12=2a$.

\section{Competitive analysis}\label{sec:analysis}

Write $t_i$, $a_i$, $N_i$, and $r_i$ for the time, scale, fresh waiting cost, and selected due scale of event $i$.
Write $F_i$ and $A_i$ for its fresh and active sets.
We first show that the events are well defined and bound the online cost by a sum of event budgets.
We then charge each event to an offline schedule.

\subsection{Event properties and online cost}

\begin{lemma}\label{lem:events}
On every finite input with positive waiting rates, the algorithm is well defined, has finitely many events, and serves all requests.
At the start of every event, $W_t(y)\le y$ for all $y\ge 0$.
If the event creates an appointment, its parameters satisfy $L+\tau V(L)=2a$ and $z+\tau V(z)\ge 2a$ for all $z\in[a,2a]$.
\end{lemma}

\begin{proof}
At initialization and immediately after each event, $W_t(y)=0$ for every $y$.
Until the next event, for every fixed $y>0$ the function $W_t(y)$ is continuous and nondecreasing in time, since newly arriving requests contribute zero waiting at arrival.
It suffices to check the threshold at the positions of fresh requests, because the ratio $W_t(y)/y$ is nonincreasing between consecutive positions.
At the next event, $W_t(y)\le y$ for every $y\ge 0$, since exceeding a positive threshold would require having met it earlier.
If no appointment is due, a threshold is attained at a positive position, which gives $N>0$ and $a>0$.
If an appointment is due, then $a\ge 2r>0$ and all due groups are included in $A$.
In either case $A$ is nonempty.

If $M>2a$, the positive rate of a request at $M$ gives $V(z)>0$ on $[a,2a]$.
The function $V$ is a right-continuous step function, and the quotient strictly decreases between its jumps.
The maximum is therefore attained at $a$ or at a position in $(a,2a)$, and it is positive and finite.
The asserted inequalities follow from the definition of the maximum, with the inequality at $2a$ following from nonnegativity.
Every new appointment is strictly later than the current event, all due appointments are canceled, and $F$ is cleared.
Thus event times strictly increase.

Suppose the input is nonempty and let $x_{\min}$ and $x_{\max}$ be its smallest and largest positions.
An event with no due appointment has $N\ge x_{\min}$, and any event with a due appointment has $a\ge 2r$.
An appointment is created only when $2a<M\le x_{\max}$.
It follows by induction that each appointment scale belongs to $[x_{\min}/2,x_{\max}/2)$.
While a group of scale $r$ is retained, every intervening event has scale less than $r$ and serves a prefix of length less than $2r$.
Hence a request at position greater than $2r$ that was present when the group was created stays pending in that group until its appointment is canceled or becomes due.
In particular every retained group is nonempty.

For each event with a due appointment, associate that event with such a request in the selected group.
The event either serves this request or assigns it a new appointment of scale at least $2r$.
Whenever a pending request is assigned a new appointment, its scale is at least that of its previous group, since only groups with scale at most $a$ can be moved into the new group of scale $a$.
Thus the selected scales of successive due events associated with one request at least double.
As all appointment scales lie in $[x_{\min}/2,x_{\max}/2)$, each request can be associated with only finitely many due events.
Each event without a due appointment uses a nonempty fresh set, and these fresh sets are disjoint.
The number of events is therefore finite.
If requests are still pending after the final arrival, a nonempty fresh set reaches a threshold in finite time, and every nonempty group has a finite appointment.
Thus all requests are eventually served.
\end{proof}

\begin{lemma}\label{lem:budget}
For each event $i$, set $B_i=N_i+2a_i$.
Then $\ALG(I)\le \sum_i B_i$.
\end{lemma}

\begin{proof}
Assign each request's waiting from its arrival to its first event to $N_i$ at that event.
After that event, any additional waiting occurs while the request belongs to an appointment group.
Assign the waiting during each period of group membership to the event that created the group.
For a group created at an event with parameters $L$ and $\tau$, the sum of the rates of its original members is $V(L)$.
Each member leaves by time $\tau$ after creation, either because its appointment becomes due, because its appointment is canceled earlier, or because it is served incidentally.
The group's waiting thus costs at most $\tau V(L)$, and the event's service costs at most $L$.
Their sum is at most $2a_i$ by Lemma~\ref{lem:events}.
If the event creates no group, $2a_i$ bounds the service alone.
\end{proof}

\subsection{Charging an event to an offline schedule}\label{sec:charging}

Fix a feasible offline schedule $O$.
We regard an offline service of length $Y$ as its own copy of $(0,Y]$, with cost given by length, and the offline waiting of a request as its own time interval, with cost given by duration multiplied by its rate.
Given an event at time $t$ and a set $S$ of requests that have arrived by $t$, choose a longest service in $O$ that serves a request in $S$ by time $t$.
Write $Y$ for its length.
If the set of eligible services is empty, set $Y=0$ and take an empty service portion.
A request of $S$ with position greater than $Y$ is therefore still pending in $O$ through time $t$.

\paragraph{Charge for the selected due appointment}
Consider an event at time $t$ with $r>0$, and let $u$ be the time when the selected appointment was created.
Write $A_u$ for the active set at appointment creation and $t=u+\tau$ for its due time.
Take $S=\{p\in A_u:x_p>r\}$.
Apply the selection convention to $S$ and let $z=\max\{r,\min\{Y,2r\}\}$.
Use the service portion $(r,z]$ if $Y>r$, with an empty portion otherwise.
When $Y\le 2r$, also use the offline waiting on $(u,t]$ of requests in $S$ at positions greater than $Y$.
If $Y>2r$, the service portion alone is worth $r$.
If $Y\le 2r$, then $z=\max\{r,Y\}$, so the waiting charge uses exactly the requests of $A_u$ at positions greater than $z$.
These requests had arrived by $u$ and remained pending offline through $t$.
With $V_u(z)=\sum_{p\in A_u,\,x_p>z}w_p$, Lemma~\ref{lem:events} gives the bound
$$(z-r)+(t-u)V_u(z)\ge r.$$
For $r=0$ the event takes no appointment charge.

\paragraph{Charge for fresh requests}
Define $J=(0,a]\setminus(r,2r]$ and $g(v)=\lvert J\cap(0,v]\rvert$ for $v\ge 0$, with $\lvert\cdot\rvert$ denoting length.
Now apply the selection convention to $F$ and use $Y$ for the length of the service selected for this set.
Take the service portion $J\cap(0,Y]$ and the offline waiting from arrival to $t$ of fresh requests at positions greater than $Y$.
Using $W_t(Y)\le\min\{Y,N\}$, the charge satisfies
$$g(Y)+N-W_t(Y)\ge g(Y)+(N-Y)_+\ge g(N),$$
where $(N-Y)_+=\max\{N-Y,0\}$.
The last inequality uses $g(N)-g(Y)\le (N-Y)_+$, since $g$ is nondecreasing and $1$-Lipschitz.

\begin{lemma}\label{lem:quarter}
At every event $i$, the total charge is at least $B_i/4$.
Every service portion used at the event lies in $(0,a_i]$ of its selected offline service.
\end{lemma}

\begin{proof}
The two charges are worth at least $r+g(N)$ in total.
If $N\ge 4r$, then $a=N/2$ and $g(N)=a-r$, so $r+g(N)=a=(N+2a)/4$.
If $N\le 4r$, then $a=2r$ and $g(N)=\min\{N,r\}\ge N/4$, which again gives $r+g(N)\ge (N+2a)/4$.
Since $a\ge 2r$, both service portions lie in $(0,a]$.
\end{proof}

\subsection{Disjointness of charges}\label{sec:disjoint}

\begin{lemma}\label{lem:disjoint}
The charges use pairwise disjoint portions of each offline service and of each request's offline waiting interval, up to endpoints.
\end{lemma}

\begin{proof}
A request $p$ belongs to exactly one fresh set, and its fresh charge ends at that event.
A due-appointment charge can use waiting for $p$ only if $p$ was active at the appointment's creation, so the charged interval begins at or after $p$'s first event.
Consider such an interval $(u,t]$, with the appointment created at $u$ and selected when due at $t$.
If $p$ is served at $u$, it never enters a subsequent active set.
Otherwise it joins the new group at $u$.
At every event strictly between $u$ and $t$, the appointment is retained.
At each intervening event, a pending $p$ therefore belongs to the retained group and stays outside the active set.
Thus every subsequent charged interval for $p$ begins at or after $t$.
The waiting charges are therefore disjoint up to endpoints.

Immediately after event $i$, all pending requests that have arrived have appointment scales at least $a_i$.
The new group, if any, has scale $a_i$, and all retained groups have larger scales.
Moreover, scales do not decrease while a request remains pending.

Suppose an offline service at time $s$ is charged at events $i<j$.
We have $s\le t_i$, so it serves no fresh request of event $j$, all of which have arrived strictly after $t_i$.
The charge at $j$ therefore comes from the selected due appointment of scale $r_j$, created at some event $k<j$.
Let $p$ be a request in its set $S$ served by this offline service, so $s_p\le s\le t_i$.
If $k<i$, the appointment was retained at event $i$, which implies $r_j>a_i$.
If $k=i$, the construction gives $r_j=a_i$.
If $k>i$, then $p$ was pending after event $i$, since it had arrived by $t_i$ and belongs to the active set at event $k$.
Its scale after event $i$ was at least $a_i$ and does not decrease before or at event $k$, which implies $r_j=a_k\ge a_i$.
Thus the portion charged at $j$ lies in $(r_j,2r_j]$, disjoint from $(0,a_i]$, which contains the portion charged at $i$.
If both charges at one event use the same offline service, they are disjoint by the definition of $J$.
\end{proof}

Let $C_i$ be the total offline charge at event $i$.
Lemma~\ref{lem:budget} bounds the algorithm's cost by the budgets, Lemma~\ref{lem:quarter} bounds each budget by four times its charge, and Lemma~\ref{lem:disjoint} bounds the total charge by the offline cost.
Consequently,
$$\ALG(I)\le\sum_i B_i\le 4\sum_i C_i\le 4\cost(O).$$
Taking the infimum over feasible offline schedules proves Theorem~\ref{thm:main}.

\appendix
\section{Zero waiting rates}\label{app:zero}

Suppose requests with zero waiting rate must also be served at finite times.
Without an end-of-input signal the deterministic competitive ratio is unbounded.
Release $n$ zero-rate requests at position $1$, each subsequent request one unit of time after the algorithm serves its predecessor.
Feasibility on each finite prefix forces the algorithm to serve its final request eventually, so the construction can continue for $n$ releases.
The online service cost is at least $n$, while an offline service of length $1$ at the last arrival covers all requests at no waiting cost.

With an end-of-input signal, a modification of the algorithm preserves the guarantee of $4$ for nonnegative rates.
If $M>2a$ but there is no positive-rate active request beyond $2a$, serve to $2a$ and place the remaining active requests in a group of scale $a$ with an infinite appointment time.
An infinite appointment may be canceled in the same way as a finite appointment, and it never triggers an event.
Once the end-of-input signal has arrived, continue the ordinary event rules until all positive-rate requests have been served, then serve any remaining requests in a single service of length $Z$, where $Z$ is their farthest position.

Every finite appointment contains, at its creation, a positive-rate request beyond twice its scale.
Such a request stays pending while the appointment is retained, so the doubling argument in Lemma~\ref{lem:events} gives finitely many due events.
As before, each event without a due appointment uses a nonempty fresh set.
After the signal, a pending positive-rate request is either fresh, in which case a fresh threshold is reached in finite time, or lies in a group with a finite appointment.
Thus the ordinary events eventually serve all positive-rate requests.
An infinite appointment contributes zero waiting cost and its creation event spends at most $2a$ on service.
The budget and charging arguments therefore apply to all ordinary events, with the appointment charge used only for finite appointments and the same scale invariant for both kinds of groups.
To charge the final service when $Z>0$, choose a pending request at position $Z$ and let $h$ be the largest scale of an ordinary event since this request arrived, or $0$ if no such event occurred.
If the request is still fresh, then $h=0$.
Otherwise it belongs to an infinite appointment, since a retained finite appointment would still contain a pending positive-rate request.
Its appointment scale is at least $h$ by the scale invariant in Lemma~\ref{lem:disjoint} and monotonicity along a pending request.
A request in a group with an infinite appointment lies beyond twice the scale of that group, so $Z>2h$.
The offline service that serves this request cannot be charged at an event before it arrived.
All ordinary events from then on use service portions within $(0,h]$.
The portion $(h,Z]$ of the offline service is consequently available for the final charge and has length at least $Z/2$.
In particular this charge covers one quarter of the final service cost, which yields the stated guarantee.

\clearpage
\bibliographystyle{elsarticle-num}
\bibliography{references}

\end{document}